\documentclass[ floatfix,twocolumn]{revtex4}
\usepackage{amsmath}
\usepackage{color}
\usepackage{amssymb}
\usepackage{graphicx}
\usepackage[utf8]{inputenc}
\usepackage{textcomp}
\usepackage{color}
\usepackage{esint}

\begin{document}

\title{Weak ferromagnetism  in altermagnets with hexagonal structure}

\author{Vladimir P.Mineev}
\affiliation{Landau Institute for Theoretical Physics, 142432 Chernogolovka, Russia}

\begin{abstract}
The problem of arising of weak ferromagnetic state in altermagnetic materials is considered.
For this purpose, the crystal  symmetry of three  antiferromagnetic states in the hexagonal compounds  FeS, CrSb and MnTe  is studied.
 All of them possesses
momentum dependent electron band splitting, what is the specific property of altermagnetic state.  
One of them realising in FeS  possesses weak ferromagnetic magnetisation. The corresponding Berry curvature of this state is even function of momentum what makes possible spontaneous Hall effect in absence of external magnetic field.
\end{abstract}

\date{\today}

\maketitle

\section{Introduction}

The observation of the Hall effect in absence of external magnetic field in hexagonal antiferromagnet FeS recently has been reported in \cite{Takagi2024}. The phenomenon was explained by means spontaneous  formation of small bulk magnetisation along the hexagonal axis. In fact, there was revealed one more example
of  effect of weak ferromagnetism discovered by I.E.Dzyaloshinskii \cite{Dzyal1957}
which can arise in some antiferromagnetic structures with particular symmetry.  

FeS is hexagonal compound existing in two antiferromagnetic states: state with anisotropy  of easy axis which is  stable at relatively low temperature and state with easy plane anisotropy. The state with easy axis anysotropy has the same structure as antiferromagnet CrSb recently discussed in \cite{Mineev2026} where was established momentum dependent electron band splitting typical for  altermagnetic state.
Here, we begin with short repetition of
description presented in this paper. As for states with easy plane anisotropy , here,  there are two possible altermagnetic structures  that differ from each other by directions of magnetic moments in the basal plane.
 It is precisely the first of these states possesses small spontaneous magnetisation  inducing the Hall effect in the absence of external magnetic field. We'll establish the electron band structure of weak ferromagnetic altermagnet state and then find its Berry curvature which serves as source of spontaneous Hall effect in FeS.
 The second easy plane anisotropy state is not realised in the FeS but is realised in another altermagnetic compound MnTe \cite{Osumi2024}. Unlike FeS antiferromagnetic MnTe does not possesses bulk magnetisation. Electron bands spin splitting in this material will be established. 
\begin{figure}
\includegraphics
[height=.3\textheight]
{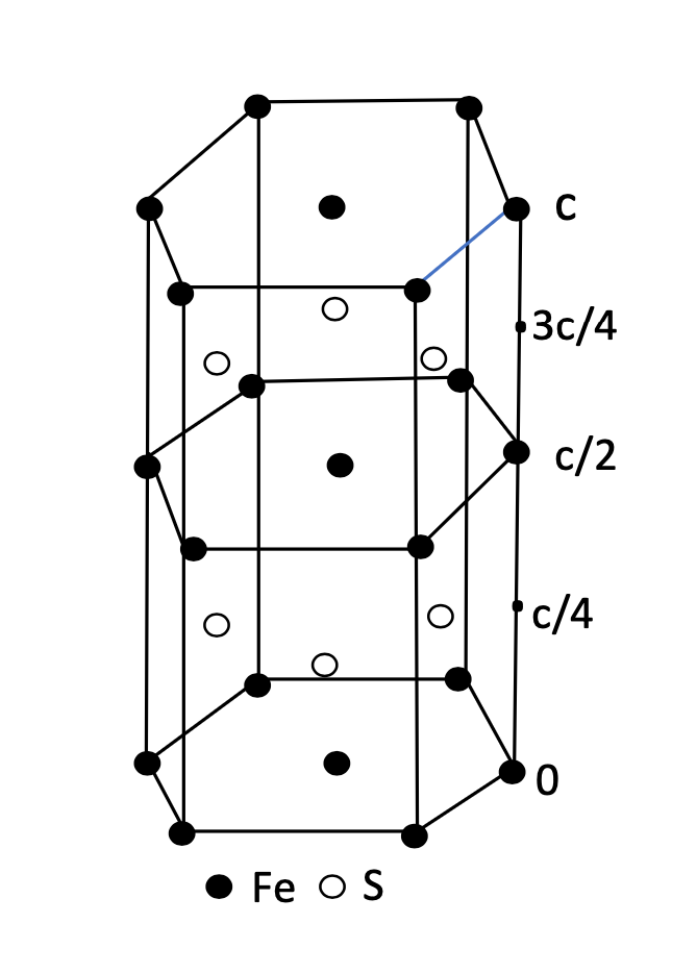}
 \caption{Crystalline structures of FeS. Black dots represent magnetic Fe ions, open circles represent nonmagnetic S ions.}
\end{figure}

\section{Easy axis anisotropy state}

The hexagonal group 
\begin{equation}
{\bf D}_{6h}\times R={\bf D}_6\times I\times R,~~~~~~~~~~~{\bf D}_6= \{ C_{n},U_n \}
\label{D}
\end{equation}
 consists of product of the group ${\bf D}_6$ and operations of space $I$ and time $R$ inversion. The group ${\bf D}_6$ consists of six rotations $C_n$ about the $\hat z$-axis by the angles $\pi n/3$ (n=0,1,...5;  $C_0=E$ is unity element) and six rotations $U_n$ by an angle $\pi$  about six axes
\begin{equation}
\hat x\cos\frac{\pi n}{6}+\hat y\sin\frac{\pi n}{6}.
\label{axes}
\end{equation}

 FeS is a metallic compound that crystallises as a hexagonal NiAs-type structure in the centrosymmetric non-symmorphic space group P63/mmc (N194).
The unit cell contains two Fe and two S atoms. 
 The symmetry group of paramagnetic state (see Fig 1.)consists of the same elements as (\ref{D}) 
but rotations with odd numbers $n=2k+1$,  $k=0,1,2$ are accompanied by a shift $t$ on half period  of crystal cell along the hexagonal axis
\begin{equation}
G_p={\bf D}^p_6\times I\times R, ~~~~~~~~~{\bf D}^p_6= \{ C_{2k},U_{2k},tC_{2k+1}, tU_{2k+1} \}
\label{G_p}
\end{equation}

\begin{figure}
\includegraphics
[height=.3\textheight]
{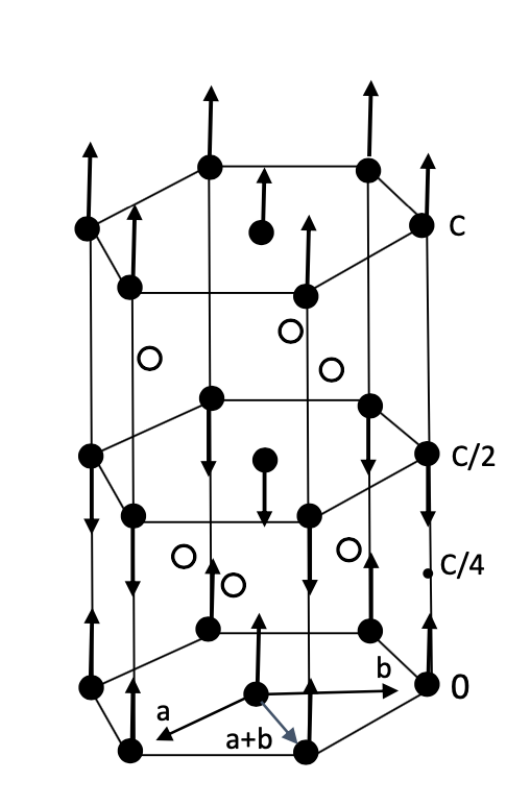}
 \caption{Crystalline and magnetic structures of FeS in the easy axis anysotropy state. See the text.
}
\end{figure}

 In  the ordered easy axis anisotropy  state  (see Fig 2.)
  some proper and improper rotations  containing the shift $t$ are accompanied by time inversion $R$ and magnetic group of symmetry is
\begin{equation}
G_{ea}={\bf D}^a_6\times I, ~~~~~~~~~{\bf D}^a_6= \{ C_{2k},RU_{2k},RtC_{2k+1}, tU_{2k+1} \}.
\label{alt}
\end{equation}
In this state the electron energy as a function of momentum and spin  of each electron energy band has the form
 \begin{equation}
\varepsilon_{\alpha\beta}({\bf k})=\varepsilon_{\bf k}\delta_{\alpha\beta}+\mbox{\boldmath$\gamma$}_{\bf k}\mbox{\boldmath$\sigma$}_{\alpha\beta}.
\label{45}
\end{equation}
Here, $\varepsilon_{\bf k}$ and  $\mbox{\boldmath$\gamma$}_{\bf k}$ are
even functions of momentum which are symmetric in respect of all operations of the group $G_{ea}$.
$\mbox{\boldmath$\sigma$}=(\sigma_x,\sigma_y,\sigma_z)$ are the Pauli matrices. 
The  simplest possible expression of vector function $\mbox{\boldmath$\gamma$}_{\bf k}$  near the $\Gamma$ point in reciprocal space that has the necessary symmetry properties   is \cite{Mineev2026}
  \begin{equation}
\mbox{\boldmath$\gamma$}^{ea}_{\bf k}=c_1\left[2k_xk_y\hat x+(k_x^2-k_y^2)\hat y\right ]+c_2k_zk_x(k_x^2-3k_y^2)\hat z.
\label{Aso}
\end{equation}

The knowledge of band energy dispersions allows  to calculate the corresponding Berry curvature.
The eigenvalues of the matrix (\ref{45}) are
\begin{equation}
    \varepsilon_{\lambda}({\bf k})=\varepsilon_{\bf k}+\lambda\gamma,~~~~~~~~ \lambda=\pm,
\label{e3}
\end{equation}
where $\gamma=|\mbox{\boldmath$\gamma$}_{\bf k}|$.
The Berry curvature for each band  with $\lambda=\pm$ is \cite{Xiao2010} 
\begin{equation}
\Omega_{ij}^{\pm}({\bf k})=\mp e_{\alpha\beta\gamma}\frac{\gamma_\alpha}{2\gamma^3}\left (\frac{\partial\gamma_\beta}{\partial k_i}\frac{\partial\gamma_\gamma}{\partial k_j}  \right ).
\label{omega}
\end{equation}
 Performing calculations   with vector $\mbox{\boldmath$\gamma$}_{\bf k}$  given by Eq. (\ref{Aso}) we find
that $\Omega_{xy}^{\pm}({\bf k})$ is the odd  function  of each of momentum components $k_x$ and $k_y$.

\section{Weak ferromagnetic state}

In easy plane anisotropy case the magnetic moments of iron ions have the tendency to be 
in the basal plane such that their common direction at planes $z=nc$ is antiparallel to their common direction at planes $z=(1/2+n)c$,  $n=0,\pm1,\pm2.... $.
Let us denote magnetic moments in the planes $z=nc$ as ${\bf m}_1$ and in the planes $z=(1/2+n)c$ as ${\bf m}_2$. It is convenient to use instead of magnetic moments  their linear combinations
\begin{equation}
{\bf L}=\frac{1}{2}({\bf m}_1-{\bf m}_2),~~~~{\bf m}=\frac{1}{2}({\bf m}_1+{\bf m}_2)
\end{equation}
such that ${\bf m}_1={\bf L}+{\bf m}$ and ${\bf m}_2=-{\bf L}+{\bf m}$.

There are two different antiferromagnetic   structures.
The first structure is when iron ions magnetic moments are almost parallel to  $\pm\hat y$ axis, but have small inclination to $\hat z$ direction (see Fig3.). 
\begin{figure}
\includegraphics
[height=.3\textheight]
{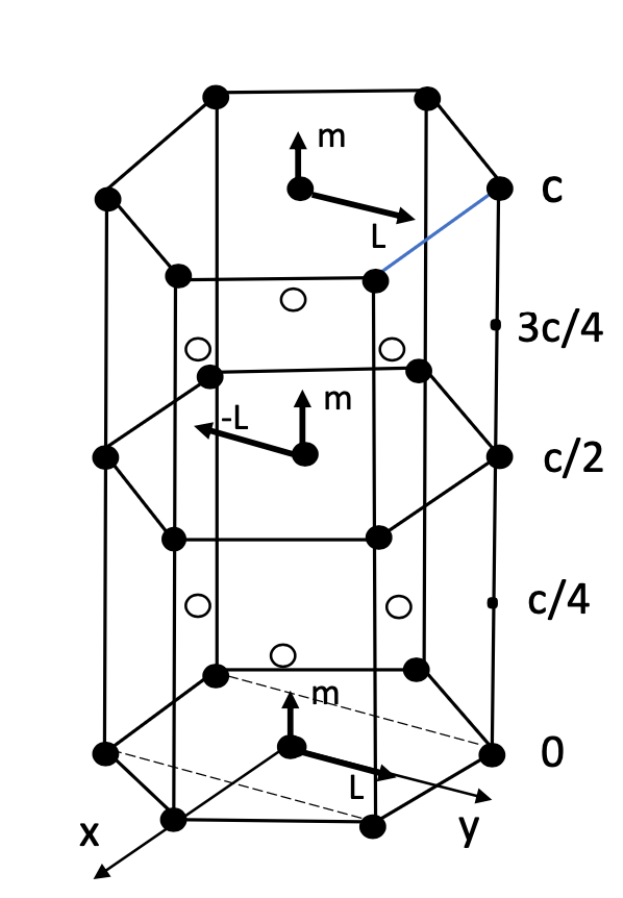}
 \caption{Crystalline and magnetic structure of FeS in the easy plane anisotropy state. Neel vectors  parallel (antiparallel) to $\hat y$ direction. See the text.
 In order not to clutter the figure, the vectors $\pm{\bf L}$ and ${\bf m}$, which are the same for all iron ions in a given basal plane, are shown only for one ion located in the center.
}
\end{figure}
In this case the initial hexagonal symmetry is lowered to orthorhombic one and its group of symmetry is
\begin{equation}
G^{epI}=(E, tC_{2z}, RC_{2x},RtC_{2y})\times I.
\end{equation} 
So, the symmetry includes operations of time inversion in combination with of proper and improper rotations. Hence, it is altermagnetic state.
The  simplest possible expression of vector function $\mbox{\boldmath$\gamma$}_{\bf k}$ invariant in respect al operations of this group is
  \begin{equation}
\mbox{\boldmath$\gamma$}^{ea}_{\bf k}=\gamma_1k_xk_z\hat x+\gamma_2k_yk_z\hat y+\gamma_3 m\hat z,
\label{Asoo}
\end{equation}
where $m=|{\bf m}|$.
It determines the electron bands splitting.

Performing  calculations with vector $\mbox{\boldmath$\gamma$}_{\bf k}$  given by Eq. (\ref{Asoo})  we obtain the Berry curvature
the   $xy$ component of the Berry tensor for this state 
\begin{eqnarray}
\Omega_{xy}^{\pm}=\pm \frac{\gamma_1\gamma_2\gamma_3mk_z^2}{2\gamma^3}.
\end{eqnarray}
Now, the Berry curvature is  even function of momentum what opens the possibility of observation of spontaneous Hall effect in absence of external magnetic field reported in \cite{Takagi2024}.

\section{band splitting in M$n$T$e$}

Another easy plane anisotropy structure is possible when magnetic moments of magnetic ions are exactly parallel to $\pm\hat x$ 
direction(see Fig4.). This state is not realised in the FeS but is realised in another altermagnetic compound MnTe \cite{Osumi2024}.

\newpage

Group of symmetry of this state is
\begin{equation}
G^{epII}=(E, tC_{2z}, C_{2x},tC_{2y})\times I.
\end{equation} 
It does not contain operation of time inversion at all. The vector $\mbox{\boldmath$\gamma$}^{ea}_{\bf k}$ determining electron energy band spin splitting  is given by the following formula
\begin{equation}
\mbox{\boldmath$\gamma$}^{ea}_{\bf k}=\gamma_1k_yk_z\hat x+\gamma_2k_xk_z\hat y+\gamma_3k_xk_y\hat z.
\end{equation}
The Berry curvature is odd function in respect both $k_x$ and $k_y$. Hence, the spontaneous Hall effect in this state is absent.

\section{Conclusion}
The visual description of crystal structures in hexagonal compounds FeS, CrSb and MnTe in different antiferromagnetic states is developed. There was shown that one of them possesses
the small spontaneous magnetisation. The Berry curvature of electron bands in this state is even function of momentum what determines the possibility of the spontaneous Hall effect in absence of external magnetic field. Two other antiferromagnetic states being altermagnetic do not possess spontaneous magnetisation.

\begin{figure}
\includegraphics
[height=.3\textheight]
{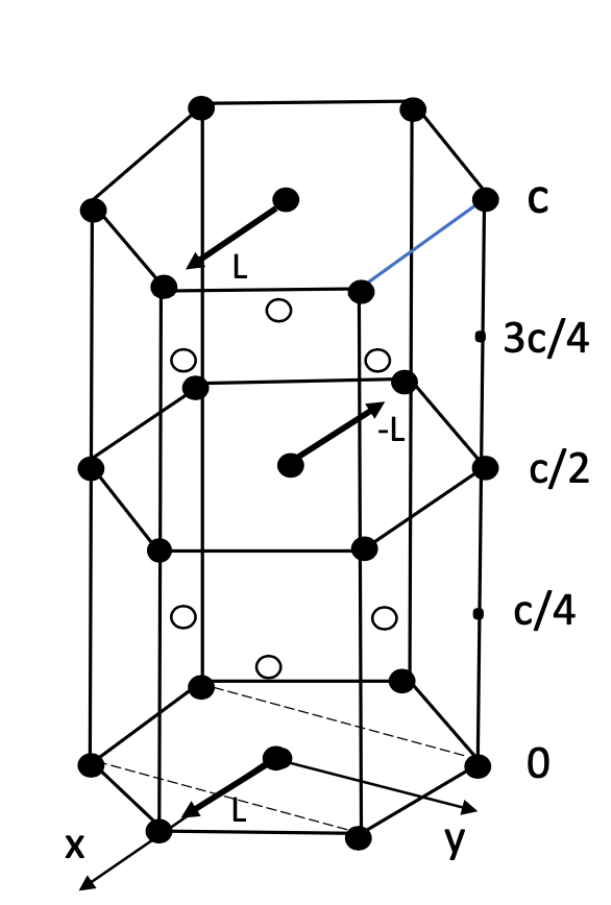}
 \caption{Antiferromagnetic structure MnTe with magnetic moments parallel (antiparallel) to $\hat x$ direction. Black dots represent magnetic Mn ions, open circles represent nonmagnetic Te ions. As in Fig.3  in order not to clutter the figure, the vectors $\pm{\bf L}$, which are the same for all iron ions in a given basal plane, are shown only for one ion located in the center.}
\end{figure}

\end{document}